\pdfoutput=1
\documentclass[10pt,twocolumn,letterpaper]{article}
\usepackage[pagenumbers]{cvpr}
\usepackage{caption}
\usepackage{microtype}
\renewcommand{\paragraph}[1]{\vspace{.3em}\noindent\textbf{#1}\hspace{0.6em}\ignorespaces}

\usepackage{booktabs}
\usepackage{amsmath}
\definecolor{cvprblue}{rgb}{0.21,0.49,0.74}
\usepackage[pagebackref,breaklinks,colorlinks,allcolors=cvprblue]{hyperref}
\graphicspath{{figures/}}
\newcommand{\nvdef}[2]{\expandafter\def\csname nv:#1\endcsname{#2}}
\newcommand{\nv}[1]{\ifcsname nv:#1\endcsname\csname nv:#1\endcsname\else\textcolor{red}{\textbf{??#1??}}\PackageWarning{nv}{undefined number #1}\fi}
\nvdef{an.bodyRatio}{0.044}
\nvdef{an.diff10m}{18}
\nvdef{an.diffAngle}{1.8}
\nvdef{an.faceOverBody}{9.3}
\nvdef{an.facePx.z03}{154}
\nvdef{an.facePx.z1}{46}
\nvdef{an.faceRatio}{0.41}
\nvdef{an.light.pct}{31}
\nvdef{an.lr16.body10}{0.37}
\nvdef{an.lr16.face03}{0.10}
\nvdef{an.nu.gauss1e8}{13}
\nvdef{an.otf.disk33}{7.6 \times 10^{-3}}
\nvdef{an.otf.disk33.pct}{0.8}
\nvdef{an.otf.diskBandMax}{2.8 \times 10^{-2}}
\nvdef{an.otf.gauss33}{3 \times 10^{-53}}
\nvdef{an.otf.truncBandMax}{1.9 \times 10^{-3}}
\nvdef{ap.a30}{49.6}
\nvdef{ap.a45}{47.9}
\nvdef{ap.a60}{47.0}
\nvdef{ap.a75}{45.7}
\nvdef{ap.aperture.ceil}{50}
\nvdef{ap.aperture.floor}{45}
\nvdef{ap.d180}{46.2}
\nvdef{ap.d225}{45.4}
\nvdef{ap.r16}{13.1}
\nvdef{ap.r4}{37.9}
\nvdef{ap.r8}{24.4}
\nvdef{ap.u0}{56.5}
\nvdef{ap50.a30}{79.6}
\nvdef{ap50.a45}{78.2}
\nvdef{ap50.a60}{77.1}
\nvdef{ap50.a75}{75.8}
\nvdef{ap50.d180}{76.9}
\nvdef{ap50.d225}{76.2}
\nvdef{ap50.r16}{28.1}
\nvdef{ap50.r4}{64.6}
\nvdef{ap50.r8}{45.9}
\nvdef{ap50.u0}{84.7}
\nvdef{ap75.a30}{52.1}
\nvdef{ap75.a45}{49.6}
\nvdef{ap75.a60}{48.5}
\nvdef{ap75.a75}{46.8}
\nvdef{ap75.d180}{47.3}
\nvdef{ap75.d225}{46.3}
\nvdef{ap75.r16}{10.4}
\nvdef{ap75.r4}{37.6}
\nvdef{ap75.r8}{22.6}
\nvdef{ap75.u0}{60.9}
\nvdef{apL.a30}{68.7}
\nvdef{apL.a45}{67.3}
\nvdef{apL.a60}{65.8}
\nvdef{apL.a75}{64.0}
\nvdef{apL.d180}{65.4}
\nvdef{apL.d225}{64.6}
\nvdef{apL.r16}{36.7}
\nvdef{apL.r4}{65.9}
\nvdef{apL.r8}{54.3}
\nvdef{apL.u0}{74.8}
\nvdef{apM.a30}{55.1}
\nvdef{apM.a45}{53.0}
\nvdef{apM.a60}{51.8}
\nvdef{apM.a75}{50.8}
\nvdef{apM.d180}{50.9}
\nvdef{apM.d225}{50.0}
\nvdef{apM.r16}{9.6}
\nvdef{apM.r4}{45.2}
\nvdef{apM.r8}{26.0}
\nvdef{apM.u0}{64.0}
\nvdef{apS.a30}{31.6}
\nvdef{apS.a45}{30.4}
\nvdef{apS.a60}{30.3}
\nvdef{apS.a75}{29.2}
\nvdef{apS.d180}{29.4}
\nvdef{apS.d225}{28.6}
\nvdef{apS.r16}{0.6}
\nvdef{apS.r4}{12.7}
\nvdef{apS.r8}{3.4}
\nvdef{apS.u0}{37.0}
\nvdef{auc.a1ft.a75}{0.681}
\nvdef{auc.a1ft.a75.hi}{0.695}
\nvdef{auc.a1ft.a75.lo}{0.668}
\nvdef{auc.a1ft.r16}{0.857}
\nvdef{auc.a1ft.r16.hi}{0.867}
\nvdef{auc.a1ft.r16.lo}{0.848}
\nvdef{auc.a1zs.a75}{0.597}
\nvdef{auc.a1zs.a75.hi}{0.611}
\nvdef{auc.a1zs.a75.lo}{0.583}
\nvdef{auc.a1zs.r16}{0.573}
\nvdef{auc.a1zs.r16.hi}{0.587}
\nvdef{auc.a1zs.r16.lo}{0.558}
\nvdef{auc.a4ft.a75}{0.670}
\nvdef{auc.a4ft.a75.hi}{0.683}
\nvdef{auc.a4ft.a75.lo}{0.657}
\nvdef{auc.a4ft.r16}{0.845}
\nvdef{auc.a4ft.r16.hi}{0.855}
\nvdef{auc.a4ft.r16.lo}{0.836}
\nvdef{auc.a4zs.a75}{0.717}
\nvdef{auc.a4zs.a75.hi}{0.730}
\nvdef{auc.a4zs.a75.lo}{0.705}
\nvdef{auc.a4zs.r16}{0.684}
\nvdef{auc.a4zs.r16.hi}{0.698}
\nvdef{auc.a4zs.r16.lo}{0.672}
\nvdef{auc.eff.a30}{0.836}
\nvdef{auc.eff.a30.hi}{0.846}
\nvdef{auc.eff.a30.lo}{0.825}
\nvdef{auc.eff.a30.z03}{0.835}
\nvdef{auc.eff.a30.z1}{0.835}
\nvdef{auc.eff.a45}{0.758}
\nvdef{auc.eff.a45.hi}{0.770}
\nvdef{auc.eff.a45.lo}{0.746}
\nvdef{auc.eff.a45.z03}{0.758}
\nvdef{auc.eff.a45.z1}{0.759}
\nvdef{auc.eff.a60}{0.712}
\nvdef{auc.eff.a60.hi}{0.725}
\nvdef{auc.eff.a60.lo}{0.700}
\nvdef{auc.eff.a60.z03}{0.712}
\nvdef{auc.eff.a60.z1}{0.712}
\nvdef{auc.eff.a75}{0.660}
\nvdef{auc.eff.a75.2d}{0.66}
\nvdef{auc.eff.a75.hi}{0.674}
\nvdef{auc.eff.a75.lo}{0.647}
\nvdef{auc.eff.a75.run2}{0.680}
\nvdef{auc.eff.a75.run2.hi}{0.694}
\nvdef{auc.eff.a75.run2.lo}{0.666}
\nvdef{auc.eff.a75.z03}{0.661}
\nvdef{auc.eff.a75.z1}{0.659}
\nvdef{auc.eff.d180}{0.770}
\nvdef{auc.eff.d180.hi}{0.781}
\nvdef{auc.eff.d180.lo}{0.758}
\nvdef{auc.eff.d180.z03}{0.772}
\nvdef{auc.eff.d180.z1}{0.769}
\nvdef{auc.eff.d225}{0.736}
\nvdef{auc.eff.d225.hi}{0.749}
\nvdef{auc.eff.d225.lo}{0.724}
\nvdef{auc.eff.d225.z03}{0.735}
\nvdef{auc.eff.d225.z1}{0.737}
\nvdef{auc.eff.r16}{0.853}
\nvdef{auc.eff.r16.hi}{0.863}
\nvdef{auc.eff.r16.lo}{0.844}
\nvdef{auc.eff.r16.z03}{0.919}
\nvdef{auc.eff.r16.z1}{0.807}
\nvdef{auc.eff.r4}{0.975}
\nvdef{auc.eff.r4.hi}{0.979}
\nvdef{auc.eff.r4.lo}{0.972}
\nvdef{auc.eff.r4.z03}{0.980}
\nvdef{auc.eff.r4.z1}{0.970}
\nvdef{auc.eff.r8}{0.947}
\nvdef{auc.eff.r8.hi}{0.952}
\nvdef{auc.eff.r8.lo}{0.942}
\nvdef{auc.eff.r8.z03}{0.963}
\nvdef{auc.eff.r8.z1}{0.934}
\nvdef{auc.eff.u0}{0.988}
\nvdef{auc.eff.u0.hi}{0.990}
\nvdef{auc.eff.u0.lo}{0.986}
\nvdef{auc.eff.u0.z03}{0.989}
\nvdef{auc.eff.u0.z1}{0.988}
\nvdef{d.ap.a30a75}{3.9}
\nvdef{d.ap.a60.mo}{10.1}
\nvdef{d.ap.a75.mo}{8.8}
\nvdef{d.ap.r4r8}{13.5}
\nvdef{d.ap.step.max}{1.7}
\nvdef{d.ap.step.min}{0.9}
\nvdef{d.ap.u0a75}{10.8}
\nvdef{d.ap50.u0a75}{8.9}
\nvdef{d.ap50.u0r16}{56.6}
\nvdef{d.ap75.u0a75}{14.1}
\nvdef{d.apL.u0a75}{10.8}
\nvdef{d.apM.u0a75}{13.2}
\nvdef{d.apS.u0a75}{7.8}
\nvdef{d.auc.a30a75}{0.176}
\nvdef{d.auc.a4zs.eff.a75}{0.057}
\nvdef{d.auc.a75.z}{0.002}
\nvdef{d.auc.d180a60}{0.06}
\nvdef{d.auc.d225a75}{0.08}
\nvdef{d.auc.mo.a75}{0.06}
\nvdef{d.auc.r16.z}{0.112}
\nvdef{d.auc.r4r8}{0.028}
\nvdef{d.auc.step.max}{0.078}
\nvdef{d.auc.step.min}{0.046}
\nvdef{gain.a75.mo.pct}{24}
\nvdef{gp.cf.a75}{0.548}
\nvdef{gp.cf.a75.hi}{0.563}
\nvdef{gp.cf.a75.lo}{0.534}
\nvdef{gp.cf.a75.z03}{0.552}
\nvdef{gp.cf.a75.z1}{0.561}
\nvdef{gp.cf.r16}{0.573}
\nvdef{gp.cf.r16.hi}{0.586}
\nvdef{gp.cf.r16.lo}{0.559}
\nvdef{gp.cf.r16.z03}{0.810}
\nvdef{gp.cf.r16.z1}{0.590}
\nvdef{gp.gfp.a75}{0.617}
\nvdef{gp.gfp.a75.hi}{0.631}
\nvdef{gp.gfp.a75.lo}{0.603}
\nvdef{gp.gfp.a75.z03}{0.617}
\nvdef{gp.gfp.a75.z1}{0.618}
\nvdef{gp.gfp.r16}{0.640}
\nvdef{gp.gfp.r16.hi}{0.654}
\nvdef{gp.gfp.r16.lo}{0.626}
\nvdef{gp.gfp.r16.z03}{0.801}
\nvdef{gp.gfp.r16.z1}{0.634}
\nvdef{gp.none.a75}{0.597}
\nvdef{gp.none.a75.hi}{0.611}
\nvdef{gp.none.a75.lo}{0.583}
\nvdef{gp.none.a75.z03}{0.601}
\nvdef{gp.none.a75.z1}{0.592}
\nvdef{gp.none.r16}{0.573}
\nvdef{gp.none.r16.hi}{0.587}
\nvdef{gp.none.r16.lo}{0.558}
\nvdef{gp.none.r16.z03}{0.874}
\nvdef{gp.none.r16.z1}{0.646}
\nvdef{gp.u0.min}{0.998}
\nvdef{long.a4.rsteps}{16,000}
\nvdef{long.a4.steps}{12,000}
\nvdef{long.a4ft.a75}{0.633}
\nvdef{long.a4ft.a75.hi}{0.646}
\nvdef{long.a4ft.a75.lo}{0.619}
\nvdef{long.a4zs.a75}{0.719}
\nvdef{long.a4zs.a75.hi}{0.731}
\nvdef{long.a4zs.a75.lo}{0.707}
\nvdef{long.eff.a75}{0.631}
\nvdef{long.eff.a75.hi}{0.646}
\nvdef{long.eff.a75.lo}{0.617}
\nvdef{long.eff.steps}{18,000}
\nvdef{mo.AP}{36.9}
\nvdef{mo.APL}{54.9}
\nvdef{mo.APM}{39.2}
\nvdef{mo.APS}{3.7}
\nvdef{mo.auc}{0.72}
\nvdef{mo.clear.AP}{53.8}
\nvdef{mo.clear.APM}{47.3}
\nvdef{mo.clear.loss.pct}{31}
\nvdef{mo.lowres.AP}{17.6}
\nvdef{real.a75.min}{0.99}
\nvdef{real.camrank.hi}{289}
\nvdef{real.camrank.lo}{30}
\nvdef{real.cos.hi}{0.08}
\nvdef{real.cos.lo}{-0.17}
\nvdef{real.imp.hi}{0.29}
\nvdef{real.imp.lo}{0.23}
\nvdef{real.n}{5}
\nvdef{real.r16.far.hi}{0.52}
\nvdef{real.r16.far.lo}{0.12}
\nvdef{real.rank.hi}{3,362}
\nvdef{real.rank.lo}{1,140}

\title{A Gaussian Aperture Camera for Person Detection Without Face Recording}
\author{Haoyang Zhang\\
University College London\\
{\tt\small haoyang.zhang.21@ucl.ac.uk}
\and
Jie Bai\\
University of East London\\
{\tt\small u2989287@uel.ac.uk}
}

\begin{document}
\twocolumn[{%
\renewcommand\twocolumn[1][]{#1}%
\maketitle
\begin{center}
\vspace{-1.5em}
\includegraphics[width=0.84\textwidth]{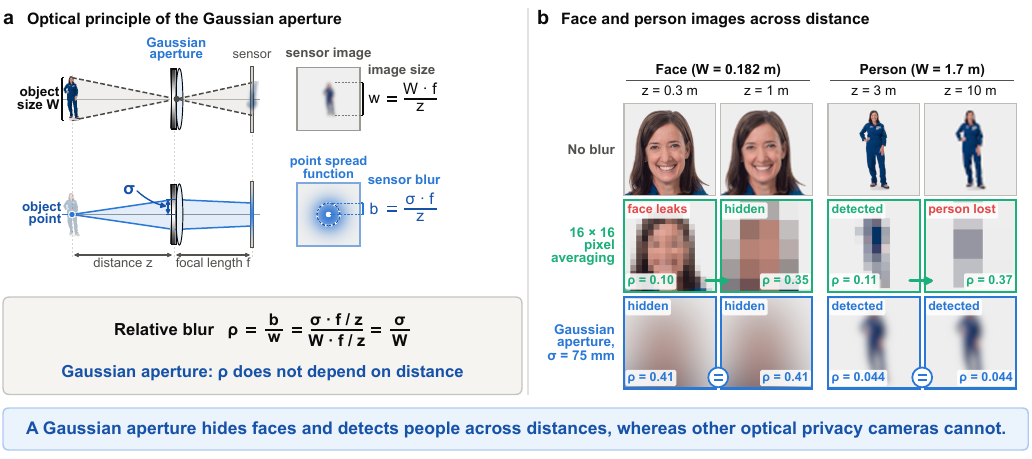}
\captionsetup{hypcap=false}
\captionof{figure}{A Gaussian aperture camera focused at infinity fixes a constant blur scale in the scene so relative blur scales inversely with physical object size rather than distance, hiding faces while preserving human body outlines across distances. (a)~When focused at infinity, both sensor image size $w = W \cdot f / z$ and sensor blur standard deviation $b = \sigma \cdot f / z$ scale as $f/z$, so relative blur $\rho = b / w = \sigma / W$ does not depend on distance $z$. (b)~Simulated face and person images across distance under No blur, $16 \times 16$ pixel averaging ($\rho$ grows with $z$, leaking the 0.3~m face at $\rho = \nv{an.lr16.face03}$ and losing the 10~m person at $\rho = \nv{an.lr16.body10}$), and our Gaussian aperture ($\sigma = 75$~mm, holding $\rho = \nv{an.faceRatio}$ on faces and $\rho = \nv{an.bodyRatio}$ on people).}
\label{fig:principle}
\captionsetup{hypcap=true}
\end{center}
\vspace{0.2em}
}]

\begin{abstract}
Public spaces often require cameras that locate people without recording who they are. Optical privacy cameras blur incoming light before capture, yet the strongest existing design loses \nv{mo.clear.loss.pct}\% of the person detection average precision (AP) of an ordinary camera without optical blur. We find that existing optical privacy cameras apply a constant pixel-width blur fixed on the sensor, which makes the blur too small on a near face and too large on a distant person. Protecting near faces therefore requires sensor blur strong enough to wash out body outlines and miss distant people. We propose a camera focused at infinity with a Gaussian aperture, an opening whose radial transmission follows a smooth Gaussian curve, so the camera fixes a constant physical blur scale in the scene that removes facial detail and keeps body outlines across distances at zero computational cost. On the COCO person detection and Labeled Faces in the Wild (LFW) face verification benchmarks, our camera raises person detection AP from \nv{mo.AP} to \nv{ap.a75} over the state-of-the-art Meta-Optics privacy camera and lowers face verification area under the receiver operating characteristic curve (AUROC, where 1.0 is full separation and 0.5 is random guessing) from \nv{mo.auc} to \nv{auc.eff.a75.2d}. We further pass real photographs of a person captured at close and far range through our camera model, and verify that the detector locates the person while the face cannot be matched to an unblurred photo of the same person even after deblurring. Defining optical blur at physical scene scale establishes a new design principle for privacy-preserving vision, where lens geometry separates human presence from personal identity before light becomes data.
\end{abstract}

\section{Introduction}
\label{sec:intro}

Shops count customers, stations monitor platform edges, and care homes detect falls. Each of these tasks requires the location of people rather than their identity, yet a conventional camera records faces in full detail. Even when software blurs faces after capture, anyone who compromises the device or raw video stream can still recover sharp faces.

Optical privacy cameras address this risk by blurring incoming light before it reaches the sensor, so the recorded pixels do not contain sharp faces. Prior designs create this blur through $k \times k$ pixel averaging, which averages each $k \times k$ block of sensor pixels into one value, as in the 16 $\times$ 12-pixel action videos of Ryoo \etal~\cite{ryoo2017privacy} and the pixel-averaging baseline of Meta-Optics~\cite{tasneem2026metaoptics}, or through a defocused lens~\cite{pittaluga2015privacy}, a learned phase mask~\cite{hinojosa2021learning,hinojosa2022privhar,lopez2024privacy}, or a metasurface~\cite{tasneem2026metaoptics}. As the current state-of-the-art (SOTA) optical privacy camera, Meta-Optics~\cite{tasneem2026metaoptics} reports \nv{mo.AP} person detection average precision (AP) on COCO~\cite{lin2014coco} and \nv{mo.auc} face verification area under the receiver operating characteristic curve (AUROC, where 1.0 is full separation and 0.5 is random guessing) on Labeled Faces in the Wild (LFW)~\cite{huang2007lfw}, losing \nv{mo.clear.loss.pct}\% of AP relative to its reference camera without optical blur (the no-blur camera, \nv{mo.clear.AP} AP).

This AP loss arises because existing optical privacy cameras apply a blur fixed on the sensor, so the blur covers the same number of pixels regardless of distance. As a person steps closer, their face covers more pixels than the sensor blur and leaks facial features, whereas a distant person shrinks onto a few blurred pixels and loses body contours (\cref{fig:principle}b). Any sensor blur strong enough to hide a near face therefore erases distant people from the detector.

Instead, we propose a camera focused at infinity with a Gaussian aperture, an opening whose radial light transmission follows $\exp(-r^2/2\sigma^2)$ with standard deviation $\sigma$ (\cref{fig:principle}a). When the lens is focused at infinity, light from a scene point at finite distance spreads on the sensor in the same proportion as the projected image of the object. The camera therefore produces a blur fixed in the scene with standard deviation $\sigma$, so the relative blur $\rho = \sigma/W$ for an object of physical object size $W$ does not depend on distance. Because a face has object size $W = 0.182$~m and a standing person has object size $W = 1.7$~m, setting $\sigma = 75$~mm blurs faces at $\rho = \nv{an.faceRatio}$ while preserving body outlines at $\rho = \nv{an.bodyRatio}$ across distances (\cref{fig:principle}b).

Focusing at infinity fixes the blur scale in the scene, yet the aperture profile still determines whether facial frequencies survive. At matched person detection, a sharp-edged circular aperture ($D = 225$~mm) has an oscillating optical transfer function (OTF) reaching \nv{an.otf.disk33.pct}\% at 33 cycles per meter (a 3~cm period typical of eyes and lips), whereas our Gaussian aperture produces a monotonic Gaussian OTF so facial frequencies vanish while body outlines remain intact.

We evaluate our Gaussian aperture camera under the Meta-Optics protocol using the same sensor geometry, person detector, and attacker, and further test it against dedicated face-recognition, white-box deblurring, and generative restoration attackers alongside real photographs processed by our camera model. This paper makes three contributions.
\begin{itemize}
\item Focusing a lens at infinity produces a blur fixed in the scene with standard deviation $\sigma$ whose relative blur $\rho = \sigma/W$ scales inversely with object size $W$, separating faces from people across distances.
\item We propose a Gaussian aperture whose sidelobe-free OTF removes the facial frequencies leaked by a circular aperture at zero computational cost.
\item Under the Meta-Optics protocol, our Gaussian aperture at $\sigma = 75$~mm raises person detection AP from \nv{mo.AP} to \nv{ap.a75} over Meta-Optics and lowers face verification AUROC from \nv{mo.auc} to \nv{auc.eff.a75.2d}, protecting near and far faces equally, resisting deblurring and generative restoration attackers, and preventing gallery face matching on real photographs.
\end{itemize}

\section{Related Work}
\label{sec:related}

\paragraph{Privacy-preserving optics.}
Prior optical privacy cameras shape a blur fixed on the sensor rather than in the scene, as first explored by Pittaluga and Koppal~\cite{pittaluga2015privacy} using lens defocus and optical masks on miniature sensors. Subsequent works jointly train phase masks or refractive lenses alongside task networks to support pose estimation~\cite{hinojosa2021learning}, action recognition~\cite{hinojosa2022privhar}, face de-identification~\cite{lopez2024privacy}, and depression recognition~\cite{pan2024opticaldr}. Related lensless systems such as LenslessFace~\cite{cai2024lensless} encode light with a learned mask so raw captures appear visually unreadable while still preserving facial identity for verification. Closest to our work, Meta-Optics~\cite{tasneem2026metaoptics} jointly optimizes a metasurface and a person detector to suppress high spatial frequencies on the sensor. Unlike these refractive, phase-mask, and metasurface cameras whose blur is fixed on the sensor, we focus the lens at infinity behind a Gaussian aperture~\cite{jacquinot1964apodisation} so the blur stays fixed in the scene.

\paragraph{Aperture design for defocus.}
Computational photography typically shapes the aperture to make defocus blur invertible for image reconstruction, the opposite of optical privacy. Coded apertures recover both depth and sharp images from a single defocused capture~\cite{levin2007image}, apertures can be optimized for deblurring quality under image noise and natural image statistics~\cite{zhou2009good}, and wavefront coding extends depth of field~\cite{dowski1995extended}. End-to-end optical designs likewise jointly train refractive or diffractive elements with reconstruction networks to restore fine detail~\cite{sitzmann2018end}. We instead select a Gaussian aperture whose smooth radial falloff removes facial frequencies.

\paragraph{Pixel averaging and software anonymization.}
Non-lens privacy pipelines rely on either $k \times k$ pixel averaging on the sensor or software anonymization after capture, and each leaves a structural vulnerability. Ryoo \etal~\cite{ryoo2017privacy} recognize human actions from $k \times k$ pixel averaging, yet its blur fixed on the sensor leaks near faces or washes out distant people. In software anonymization, adversarial degradations hide private attributes~\cite{wu2018towards}, face-modification networks alter faces for action detection~\cite{ren2018learning}, and DartBlur suppresses face-blurring artifacts for object detectors~\cite{jiang2023dartblur}. These software approaches require a sharp raw capture first, whereas our Gaussian aperture removes facial frequencies before the sensor records any pixel.

\paragraph{Attacks on blurred faces.}
Human inability to recognize a blurred face does not ensure privacy, as neural networks trained directly on degraded images recover identity that eludes human observers~\cite{mcpherson2016defeating}, and same-session hair or clothing cues also aid re-identification~\cite{oh2016faceless}. Quality-adaptive face recognizers such as AdaFace~\cite{kim2022adaface} further strengthen matching on degraded inputs, while generative face restorers such as GFPGAN~\cite{wang2021gfpgan} and CodeFormer~\cite{zhou2022codeformer} synthesize sharp facial structure from learned priors. We therefore test our camera against face-recognition attackers fine-tuned on its blurred outputs, a white-box deblurring attacker trained with exact knowledge of the optical blur, and generative restoration attackers using pretrained face priors.

\section{Blur Fixed in the Scene}
\label{sec:method}

\subsection{Distance-invariant relative blur}
Focusing a thin lens of focal length $f$ at infinity makes the relative blur of an object independent of its distance $z$ from the camera. A scene point at finite distance $z$ converges behind the focal-plane sensor and spreads across the sensor into a scaled copy of the aperture. For an aperture whose transmission has radial standard deviation $\sigma$, the point spread function on the sensor has standard deviation $b = \sigma f/z$~\cite{goodman2005fourier}. An object of physical object size $W$ (face width or person height) at distance $z$ forms a sensor image of size $w = Wf/z$, so we define the relative blur $\rho$ as
\begin{equation}
\rho = \frac{b}{w} = \frac{\sigma f/z}{W f/z} = \frac{\sigma}{W}.
\label{eq:ratio}
\end{equation}
Because $z$ and $f$ cancel in \cref{eq:ratio}, the relative blur $\rho$ is independent of distance and focal length and corresponds to a blur fixed in the scene with standard deviation $\sigma$. At $\sigma = 75$~mm, a face of width $W = 0.182$~m receives $\rho = \nv{an.faceRatio}$ whereas a standing person of height $W = 1.7$~m receives $\rho = \nv{an.bodyRatio}$, so the camera blurs faces \nv{an.faceOverBody} times more strongly than people across distances.

Geometric optics models this sensor blur accurately because visible-light diffraction across our aperture spans only \nv{an.diff10m}\,\textmu m in the scene at 10~m, more than three orders of magnitude below $\sigma = 75$~mm (see supplementary material).

\begin{figure}[t]
\centering
\includegraphics[width=0.82\columnwidth]{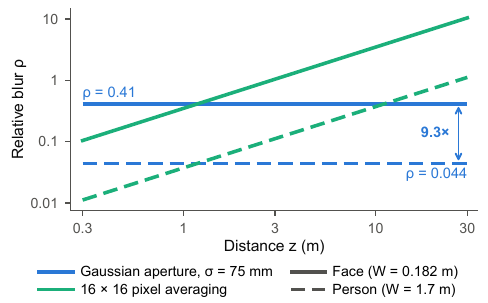}
\caption{A Gaussian aperture keeps relative blur $\rho$ constant across distances, whereas $16 \times 16$ pixel averaging leaves close faces weakly blurred and blurs distant people most strongly. Analytical curves from \cref{eq:ratio} compare our Gaussian aperture ($\sigma = 75$~mm, blue) and $16 \times 16$ pixel averaging (green) on the Meta-Optics sensor~\cite{tasneem2026metaoptics} for a 0.182~m face (solid) and a 1.7~m person (dashed).}
\label{fig:distance}
\end{figure}

By contrast, $k \times k$ pixel averaging merges each $k \times k$ block of sensor pixels into one value, so its blur $b = kp$ stays fixed on the sensor and relative blur $\rho = b/w = kpz/(Wf)$ grows linearly with $z$. \Cref{fig:distance} compares this scaling with our Gaussian aperture on the Meta-Optics sensor~\cite{tasneem2026metaoptics}, where our camera holds $\rho = \nv{an.faceRatio}$ on faces and $\rho = \nv{an.bodyRatio}$ on people, whereas $16 \times 16$ pixel averaging drops to $\rho = \nv{an.lr16.face03}$ on a 0.3~m face and rises to $\rho = \nv{an.lr16.body10}$ on a 10~m person.

\subsection{Sidelobe-free frequency suppression}
While \cref{eq:ratio} fixes the blur scale in the scene, the spatial profile of that blur follows the radial intensity transmission of the aperture. A sharp-edged circular aperture of diameter $D$ projects a uniform disk blur of diameter $D$ in the scene. Its OTF at scene spatial frequency $\nu$ in cycles per meter equals $2J_1(\pi D\nu)/(\pi D\nu)$, where the first-kind Bessel function $J_1$ introduces oscillating sidelobes. By contrast, our Gaussian aperture has intensity transmission $\exp(-r^2/(2\sigma^2))$ at radius $r$, which produces a Gaussian scene blur of standard deviation $\sigma$ and a sidelobe-free OTF $\exp(-2\pi^2\sigma^2\nu^2)$ that decays monotonically with $\nu$.

Both OTFs preserve the low spatial frequencies of human body outlines, yet they diverge sharply at the higher spatial frequencies of facial features. Facial features such as eyes and lips have spatial periods of 2.5 to 5~cm, which correspond to scene spatial frequencies $\nu$ of 20 to 40 cycles per meter. At $\nu = 33$ cycles per meter (a 3~cm period), a circular aperture of diameter $D = 225$~mm that matches our $\sigma = 75$~mm Gaussian aperture in person detection (\cref{sec:soft-edge}) still has an OTF magnitude of $\nv{an.otf.disk33}$. By contrast, our Gaussian aperture with $\sigma = 75$~mm already drops below an OTF magnitude of $10^{-8}$ at $\nu = \nv{an.nu.gauss1e8}$ cycles per meter and reaches $\nv{an.otf.gauss33}$ at $\nu = 33$ cycles per meter. A 32-bit floating-point image has a numerical precision floor of about $10^{-7}$, so our Gaussian aperture pushes this facial frequency band below numerical precision even before sensor noise. Consequently, a deblurring network cannot reconstruct facial features from frequencies that have vanished below numerical precision.

In hardware, a physical lens requires a finite opening radius. We therefore cut the Gaussian transmission at radius $r = 2.5\sigma$, so the clear aperture, defined as the unobstructed opening diameter $5\sigma$, equals 375~mm at $\sigma = 75$~mm. Although cutting the Gaussian tail introduces weak OTF ripples, their OTF magnitude across $\nu = 20$ to 40 cycles per meter stays below $\nv{an.otf.truncBandMax}$, compared with $\nv{an.otf.diskBandMax}$ for the $D = 225$~mm circular aperture in the same band. Our main experiments evaluate the uncut Gaussian aperture, and the supplementary material confirms that a Gaussian aperture cut at $2.5\sigma$ yields the same face privacy.

\subsection{Sensor equivalence and optical parameters}
\Cref{eq:ratio} implies that a noise-free image depends only on each object's size in pixels and relative blur $\rho = \sigma/W$, independent of focal length $f$ or sensor format. Simulating our Gaussian aperture on the Meta-Optics sensor geometry~\cite{tasneem2026metaoptics} therefore transfers directly to any physical lens matching the object size in pixels and scene-blur standard deviation $\sigma$.

With a 375~mm clear aperture at $\sigma = 75$~mm, the horizontal field of view depends on sensor width and f-number, the focal length over the $5\sigma$ clear aperture (see supplementary material), spanning 5.5$^\circ$ on full-frame at F/1 and 11.0$^\circ$ at F/0.5 for long-range corridor or platform mounting. Because the camera intentionally blurs fine detail, an inexpensive Fresnel lens or mirror can supply the large clear aperture alongside a printed gradient film.

\section{Experimental Setup}
\label{sec:setup}

We adopt the evaluation protocol of Meta-Optics~\cite{tasneem2026metaoptics} so that our comparisons use the same sensor geometry, person detector, and baseline face attacker. Its sensor records $320 \times 320$ pixels at pixel pitch $p = 15.8$\,\textmu m behind a lens of focal length $f = 4$~mm. Following this protocol, we render noise-free 32-bit floating-point RGB images and apply the same optical blur across the three color channels. Full simulation details and code listings appear in the supplementary material.

\paragraph{Cameras.}
We compare five camera designs across our detection and privacy benchmarks. The no-blur camera serves as an unblurred reference. Our Gaussian aperture is focused at infinity and sweeps $\sigma \in \{30, 45, 60, 75\}$~mm (giving sensor blur $b = 63.3$ and $19.0$ pixels on a 0.3~m and 1~m face at $\sigma = 75$~mm, see supplementary material). The circular aperture is likewise focused at infinity with diameter $D \in \{180, 225\}$~mm. For $k \times k$ pixel averaging, we average each $k \times k$ sensor block with $k \in \{4, 8, 16\}$ and resize the result back to $320 \times 320$ pixels using bilinear interpolation. Finally, for Meta-Optics~\cite{tasneem2026metaoptics}, we cite the detection and privacy numbers reported in their paper.

\paragraph{Person detection.}
We render COCO~\cite{lin2014coco} images with their long side scaled to 320 pixels to match the sensor width. Because COCO provides no depth maps, we apply \cref{eq:ratio} directly with standing height $W = 1.7$~m, so a person of projected height $w$ pixels receives sensor blur $b = (\sigma/W)w$ pixels (and disk diameter $(D/W)w$ pixels for the circular aperture). We estimate $w$ from visible keypoint segment lengths calibrated to the box height of standing people, taking the larger of this estimate and the bounding-box height while assigning background pixels the blur of the nearest person (see supplementary material). For each camera setting, we fine-tune a COCO-pretrained Faster R-CNN~\cite{ren2015faster} with a ResNet-50 FPN backbone~\cite{lin2017fpn} as a single-class person detector on 16,000 rendered training images for 6 epochs and evaluate on the 2,693 images of COCO val2017 that contain people. We measure person detection by COCO AP (IoU 0.50:0.95), AP$_{50}$, AP$_{75}$, and AP$_S$, AP$_M$, and AP$_L$ for small, medium, and large people (higher is better).

\paragraph{Face privacy.}
We place each LFW~\cite{huang2007lfw} face at $z = 0.3$~m or $z = 1$~m with equal probability, assuming a physical face width of $W = 0.182$~m. Each face therefore covers an image width of $w = \nv{an.facePx.z03}$ pixels at 0.3~m and $w = \nv{an.facePx.z1}$ pixels at 1~m on the sensor. We render each face through the camera model, align it to $112 \times 112$ pixels, and pass it to a face attacker. The attacker scores each of the 6,000 standard LFW verification pairs by the cosine similarity between its two face embeddings. We evaluate face verification AUROC~\cite{fawcett2006roc} across these similarity scores, where 1.0 indicates complete separation and 0.5 indicates random guessing, so lower AUROC toward 0.5 corresponds to stronger face privacy. In our tables, we report 95\% confidence intervals in brackets computed from 1,000 bootstrap resamples of the pairs~\cite{efron1993bootstrap}.

\paragraph{Threat model.}
We evaluate a white-box threat model in which an attacker obtains the blurred images stored by the camera and seeks to identify the people in them. With full knowledge of the camera optics and sensor geometry, the attacker can render unlimited training faces through the exact optical blur model and, in gallery search, also holds an unblurred photo of the target person. However, the attacker has no access to unblurred captures from the deployed camera.

\paragraph{Attackers.}
We evaluate four attacker families spanning seven configurations. First, following Meta-Optics~\cite{tasneem2026metaoptics}, the EfficientNet-B0 attacker~\cite{tan2019efficientnet} initializes from ImageNet weights and is fine-tuned on blurred faces to classify identities. Second, AdaFace~\cite{kim2022adaface} uses an IR-50 backbone pretrained on MS1MV2~\cite{deng2019arcface}. AdaFace adapts its angular margin to image quality and recognizes degraded faces more accurately than fixed-margin recognizers. Third, the deblurring attacker pairs a U-Net~\cite{ronneberger2015unet} restorer with AdaFace so that the U-Net reconstructs the face before AdaFace compares embeddings. We train the U-Net for 8,000 steps on paired blurred and unblurred faces using a pixel $L_1$ loss and a frozen-AdaFace feature cosine loss. For fine-tuned variants, we train the recognition backbone (EfficientNet-B0 or AdaFace) for 6,000 steps on 60,000 CelebA~\cite{liu2015celeba} images (9,721 identities) rendered through the same camera at 0.3~m and 1~m. Frozen variants keep the public AdaFace weights unchanged, and our fourth family applies pretrained generative face restorers GFPGAN~\cite{wang2021gfpgan} and CodeFormer~\cite{zhou2022codeformer} with their public weights before frozen AdaFace.

\section{Results}
\label{sec:results}

\begin{figure}[t]
\centering
\includegraphics[width=0.82\columnwidth]{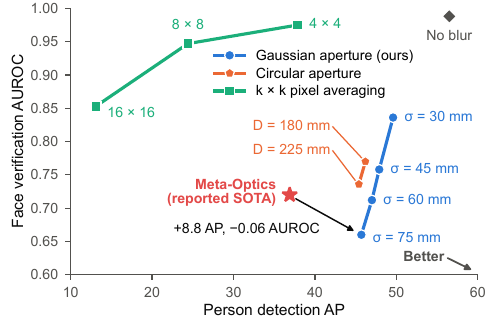}
\caption{Our Gaussian aperture retains high person detection AP as it lowers face verification AUROC, improving over Meta-Optics~\cite{tasneem2026metaoptics} (red star) by \nv{d.ap.a75.mo} AP and \nv{d.auc.mo.a75} AUROC at $\sigma = 75$~mm. Markers evaluate each simulated camera on COCO person detection and LFW face verification against the fine-tuned EfficientNet-B0 attacker (lower right is better).}
\label{fig:tradeoff}
\end{figure}

\subsection{Person detection and face privacy trade-off}
We first compare our Gaussian aperture against cameras with blur fixed on the sensor ($k \times k$ pixel averaging and Meta-Optics~\cite{tasneem2026metaoptics}) on COCO person detection and LFW face verification against the EfficientNet-B0 attacker (\cref{fig:tradeoff}, \cref{tab:main}), and find that fixing blur in the scene simultaneously raises person detection AP and lowers face verification AUROC. Under $k \times k$ pixel averaging, person detection degrades rapidly as block size grows. At $16 \times 16$, AP falls to \nv{ap.r16} while AUROC remains high at \nv{auc.eff.r16}. By contrast, the Gaussian and circular apertures maintain AP between \nv{ap.aperture.floor} and \nv{ap.aperture.ceil} across their parameter sweeps while pushing AUROC far below $k \times k$ pixel averaging. Meta-Optics~\cite{tasneem2026metaoptics} reports \nv{mo.AP} AP and \nv{mo.auc} AUROC, whereas our Gaussian aperture at $\sigma = 75$~mm raises AP by \nv{d.ap.a75.mo} points to \nv{ap.a75} and lowers AUROC by \nv{d.auc.mo.a75} to \nv{auc.eff.a75}, and at $\sigma = 60$~mm raises AP by \nv{d.ap.a60.mo} points to \nv{ap.a60} at a comparable \nv{auc.eff.a60} AUROC. The largest gain appears on small people, where $\sigma = 75$~mm reaches \nv{apS.a75} AP$_S$ compared with \nv{mo.APS} for Meta-Optics~\cite{tasneem2026metaoptics}, alongside consistent gains on medium and large people (\cref{tab:main}).

\begin{table*}[t]
\centering
\small
\setlength{\tabcolsep}{4.5pt}
\begin{tabular}{llrrrrrrc}
\toprule
Camera & Setting & AP $\uparrow$ & AP$_{50}$ $\uparrow$ & AP$_{75}$ $\uparrow$ & AP$_S$ $\uparrow$ & AP$_M$ $\uparrow$ & AP$_L$ $\uparrow$ & AUROC $\downarrow$ \\
\midrule
No blur &  & 56.5 & 84.7 & 60.9 & 37.0 & 64.0 & 74.8 & 0.988 {\scriptsize[0.986, 0.990]} \\
\midrule
Gaussian aperture (ours) & $\sigma=30$ mm & \textbf{49.6} & \textbf{79.6} & \textbf{52.1} & \textbf{31.6} & \textbf{55.1} & \textbf{68.7} & 0.836 {\scriptsize[0.825, 0.846]} \\
 & $\sigma=45$ mm & 47.9 & 78.2 & 49.6 & 30.4 & 53.0 & 67.3 & 0.758 {\scriptsize[0.746, 0.770]} \\
 & $\sigma=60$ mm & 47.0 & 77.1 & 48.5 & 30.3 & 51.8 & 65.8 & 0.712 {\scriptsize[0.700, 0.725]} \\
 & $\sigma=75$ mm & 45.7 & 75.8 & 46.8 & 29.2 & 50.8 & 64.0 & \textbf{0.660} {\scriptsize[0.647, 0.674]} \\
\midrule
Circular aperture & $D=180$ mm & 46.2 & 76.9 & 47.3 & 29.4 & 50.9 & 65.4 & 0.770 {\scriptsize[0.758, 0.781]} \\
 & $D=225$ mm & 45.4 & 76.2 & 46.3 & 28.6 & 50.0 & 64.6 & 0.736 {\scriptsize[0.724, 0.749]} \\
\midrule
$k \times k$ pixel averaging & $4 \times 4$ & 37.9 & 64.6 & 37.6 & 12.7 & 45.2 & 65.9 & 0.975 {\scriptsize[0.972, 0.979]} \\
 & $8 \times 8$ & 24.4 & 45.9 & 22.6 & 3.4 & 26.0 & 54.3 & 0.947 {\scriptsize[0.942, 0.952]} \\
 & $16 \times 16$ & 13.1 & 28.1 & 10.4 & 0.6 & 9.6 & 36.7 & 0.853 {\scriptsize[0.844, 0.863]} \\
\midrule
Meta-Optics~\cite{tasneem2026metaoptics} & reported & 36.9 & n/a & n/a & 3.7 & 39.2 & 54.9 & 0.72 {\scriptsize$\pm$0.03} \\
Meta-Optics, $16 \times 16$ pixel averaging~\cite{tasneem2026metaoptics} & reported & 17.6 & n/a & n/a & 0.7 & 19.3 & 42.5 & n/a \\
\bottomrule
\end{tabular}

\caption{Person detection on COCO val2017 ($\uparrow$ higher is better) and face verification AUROC on LFW ($\downarrow$ lower toward 0.5 is better) against the fine-tuned EfficientNet-B0 attacker (95\% bootstrap CIs in brackets; $\pm$ spread and n/a cited from Meta-Optics~\cite{tasneem2026metaoptics}; bold marks the best of our cameras per column).}
\label{tab:main}
\end{table*}

Because our Gaussian aperture holds relative blur $\rho = \sigma/W$ constant at \nv{an.bodyRatio} regardless of each person's projected size, it preserves detection across small, medium and large people rather than erasing distant small people. Relative to the no-blur camera, our Gaussian aperture at $\sigma = 75$~mm lowers AP$_S$, AP$_M$ and AP$_L$ by \nv{d.apS.u0a75}, \nv{d.apM.u0a75} and \nv{d.apL.u0a75} points. While distant or partially occluded people still reach \nv{apS.a75} AP$_S$ under our Gaussian aperture compared with \nv{apS.u0} for the no-blur camera, $16 \times 16$ pixel averaging collapses AP$_S$ to \nv{apS.r16} as small people merge into one coarse block.

\begin{figure*}[t]
\centering
\includegraphics[width=0.84\textwidth]{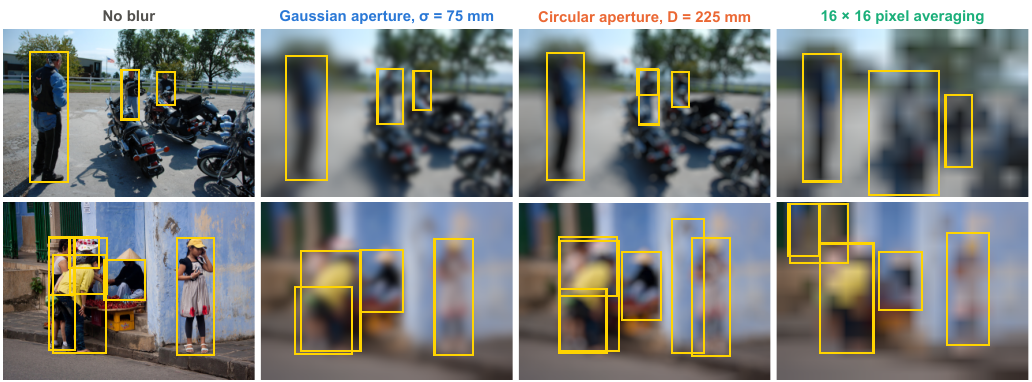}
\caption{Our Gaussian aperture removes facial detail while keeping detection boxes accurately on people, whereas $16 \times 16$ pixel averaging places false boxes over motorcycles and walls. Two COCO val2017 scenes are shown with detections (confidence $\ge 0.5$, yellow boxes) from each camera's fine-tuned Faster R-CNN.}
\label{fig:qual}
\end{figure*}

Most of the AP drop under our Gaussian aperture arises from looser bounding-box localization, while the detector still finds most people. Relative to the no-blur camera, our Gaussian aperture at $\sigma = 75$~mm lowers AP$_{50}$ by only \nv{d.ap50.u0a75} points, from \nv{ap50.u0} to \nv{ap50.a75}, and overall AP by \nv{d.ap.u0a75} points, from \nv{ap.u0} to \nv{ap.a75}. At the stricter IoU 0.75 threshold, the AP$_{75}$ drop widens to \nv{d.ap75.u0a75} points, from \nv{ap75.u0} to \nv{ap75.a75}, because the blurred body outline softens each person's exact boundary by a few pixels. By contrast, $16 \times 16$ pixel averaging loses \nv{d.ap50.u0r16} points on AP$_{50}$, down to \nv{ap50.r16}, so its detector misses most people outright. \Cref{fig:qual} illustrates this on two validation scenes, where our Gaussian aperture hides faces while keeping detection boxes centered on people, whereas $16 \times 16$ pixel averaging draws false boxes over background clutter.

\begin{table*}[t]
\centering
\small
\setlength{\tabcolsep}{6pt}
\begin{tabular}{llccc}
\toprule
 & & \multicolumn{3}{c}{Face verification AUROC $\downarrow$} \\
\cmidrule(lr){3-5}
Attacker & Training & Gaussian aperture, $\sigma=75$ mm & $16 \times 16$ pixel averaging & Meta-Optics~\cite{tasneem2026metaoptics}, reported \\
\midrule
EfficientNet-B0 & fine-tuned & 0.660 {\scriptsize[0.647, 0.674]} & 0.853 {\scriptsize[0.844, 0.863]} & 0.72 {\scriptsize$\pm$0.03} \\
\midrule
AdaFace & frozen & 0.597 {\scriptsize[0.583, 0.611]} & 0.573 {\scriptsize[0.558, 0.587]} & n/a \\
 & fine-tuned & 0.681 {\scriptsize[0.668, 0.695]} & 0.857 {\scriptsize[0.848, 0.867]} & n/a \\
\midrule
Deblurring + AdaFace & frozen & 0.717 {\scriptsize[0.705, 0.730]} & 0.684 {\scriptsize[0.672, 0.698]} & n/a \\
 & fine-tuned & 0.670 {\scriptsize[0.657, 0.683]} & 0.845 {\scriptsize[0.836, 0.855]} & n/a \\
\midrule
GFPGAN + AdaFace & frozen & 0.617 {\scriptsize[0.603, 0.631]} & 0.640 {\scriptsize[0.626, 0.654]} & n/a \\
CodeFormer + AdaFace & frozen & 0.548 {\scriptsize[0.534, 0.563]} & 0.573 {\scriptsize[0.559, 0.586]} & n/a \\
\bottomrule
\end{tabular}

\caption{Face verification AUROC ($\downarrow$) on LFW across seven attackers for our Gaussian aperture ($\sigma = 75$~mm), $16 \times 16$ pixel averaging and Meta-Optics~\cite{tasneem2026metaoptics} (95\% bootstrap CIs in brackets; $\pm$ spread and n/a from~\cite{tasneem2026metaoptics}). Fine-tuned rows train the recognition backbone on camera-rendered CelebA faces, whereas frozen rows keep public weights unchanged.}
\label{tab:attackers}
\end{table*}

\subsection{Soft Gaussian versus sharp circular edges}
\label{sec:soft-edge}
To isolate the effect of the aperture profile from overall blur scale, we compare our Gaussian aperture against the sharp-edged circular aperture at matched person detection AP and find that the smooth Gaussian falloff further lowers face verification AUROC. Our Gaussian aperture at $\sigma = 60$~mm (\nv{ap.a60} AP) lowers AUROC to \nv{auc.eff.a60}, compared with \nv{auc.eff.d180} for the circular aperture at $D = 180$~mm (\nv{ap.d180} AP). Likewise, our Gaussian aperture at $\sigma = 75$~mm (\nv{ap.a75} AP) lowers AUROC to \nv{auc.eff.a75}, compared with \nv{auc.eff.d225} for the circular aperture at $D = 225$~mm (\nv{ap.d225} AP). At matched or slightly higher AP, our Gaussian aperture therefore lowers AUROC by \nv{d.auc.d180a60} to \nv{d.auc.d225a75}, confirming the prediction in \cref{sec:method} that eliminating OTF sidelobes removes residual facial frequencies.

\subsection{Person detection at matched face privacy}
Under a fixed privacy target matching the \nv{mo.auc} AUROC of Meta-Optics~\cite{tasneem2026metaoptics}, our Gaussian aperture is the only tested camera that reaches this level, already at $\sigma = 60$~mm (\nv{auc.eff.a60} AUROC), where it raises person detection AP by \nv{d.ap.a60.mo} points from \nv{mo.AP} to \nv{ap.a60}. By contrast, the circular aperture stops at \nv{auc.eff.d225} AUROC even at its largest tested diameter, $D = 225$~mm, and stays above \nv{mo.auc} across our sweep. Meanwhile, $k \times k$ pixel averaging stays at \nv{auc.eff.r16} AUROC even at $16 \times 16$, where its AP has already collapsed to \nv{ap.r16}.

\begin{table}[t]
\centering
\small
\setlength{\tabcolsep}{3.5pt}
\begin{tabular}{llcc}
\toprule
 & & \multicolumn{2}{c}{Face verification AUROC $\downarrow$} \\
\cmidrule(lr){3-4}
Camera & Setting & Face at 0.3 m & Face at 1 m \\
\midrule
No blur &  & 0.989 & 0.988 \\
\midrule
Gaussian aperture & $\sigma=30$ mm & 0.835 & 0.835 \\
(ours) & $\sigma=45$ mm & 0.758 & 0.759 \\
 & $\sigma=60$ mm & 0.712 & 0.712 \\
 & $\sigma=75$ mm & \textbf{0.661} & \textbf{0.659} \\
\midrule
Circular aperture & $D=180$ mm & 0.772 & 0.769 \\
 & $D=225$ mm & 0.735 & 0.737 \\
\midrule
$k \times k$ pixel & $4 \times 4$ & 0.980 & 0.970 \\
averaging & $8 \times 8$ & 0.963 & 0.934 \\
 & $16 \times 16$ & 0.919 & 0.807 \\
\bottomrule
\end{tabular}

\caption{Face verification AUROC ($\downarrow$) on LFW at $z = 0.3$~m ($w = \nv{an.facePx.z03}$~px) and $z = 1$~m ($w = \nv{an.facePx.z1}$~px) against the fine-tuned EfficientNet-B0 attacker trained across both distances. Bold marks the best privacy-camera result per column (excluding No blur).}
\label{tab:distance}
\end{table}

\begin{figure*}[t]
\centering
\includegraphics[width=0.84\textwidth]{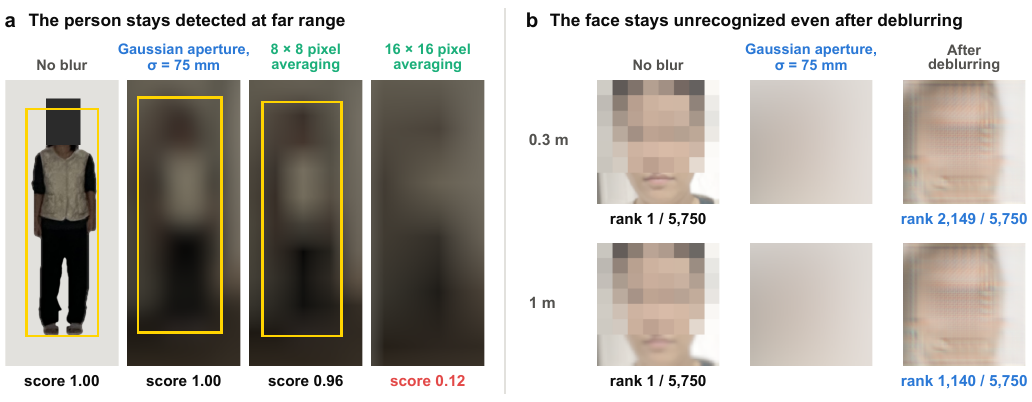}
\caption{Our Gaussian aperture ($\sigma = 75$~mm) keeps a distant person detectable while leaving the face unrecognized against an unblurred gallery photo even after white-box deblurring. Real photographs of one adult volunteer passed through each simulated camera show (a)~far-range Faster R-CNN person detections (boxes for confidence $\ge 0.5$, person confidence below) and (b)~close-range faces at $z = 0.3$, 1~m with gallery rank among 5,750 identities under No blur and our strongest deblurring attacker with frozen AdaFace (No blur masked only for display).}
\label{fig:realphoto}
\end{figure*}

\subsection{Selecting the scene-blur standard deviation \texorpdfstring{$\sigma$}{sigma}}
To select our primary operating point $\sigma$ for the remaining evaluations, we examine the marginal detection cost of stronger privacy across $\sigma = 30$, 45, 60, 75~mm and find that privacy improves steeply while person detection stays high. Across our sweep from $\sigma = 30$~mm to $\sigma = 75$~mm, person detection AP drops by only \nv{d.ap.a30a75} points while face verification AUROC falls by \nv{d.auc.a30a75} (the steep blue curve in \cref{fig:tradeoff}). Each 15~mm increment in $\sigma$ costs just \nv{d.ap.step.min} to \nv{d.ap.step.max} points of AP while lowering AUROC by \nv{d.auc.step.min} to \nv{d.auc.step.max}. By contrast, $k \times k$ pixel averaging suffers a flat trade-off slope, as going from $4 \times 4$ to $8 \times 8$ loses \nv{d.ap.r4r8} points of AP while lowering AUROC by only \nv{d.auc.r4r8}. Because detection remains strong above \nv{ap.aperture.floor} AP across this range, we adopt $\sigma = 75$~mm (\nv{ap.a75} AP, \nv{auc.eff.a75} AUROC, 375~mm clear aperture) as our primary setting, as larger $\sigma$ would lower AUROC further at the cost of a larger $5\sigma$ clear aperture.

\subsection{Stronger attackers}
Because Meta-Optics~\cite{tasneem2026metaoptics} evaluates only the EfficientNet-B0 attacker, we test our seven attacker configurations in \cref{tab:attackers} on our Gaussian aperture ($\sigma = 75$~mm) and $16 \times 16$ pixel averaging, and find that our camera resists dedicated AdaFace attackers, the white-box deblurring attacker, and generative restoration attackers alike. On our Gaussian aperture, the fine-tuned EfficientNet-B0 and AdaFace attackers stay at \nv{auc.eff.a75} and \nv{auc.a1ft.a75}, while the strongest attack across \cref{tab:attackers} is the deblurring attacker, which reaches \nv{auc.a4zs.a75} when AdaFace is frozen (\nv{d.auc.a4zs.eff.a75} above EfficientNet-B0) and \nv{auc.a4ft.a75} when fine-tuned. The frozen variant scores higher because the U-Net is trained to match the public AdaFace embedding space before CelebA fine-tuning shifts those weights, yet even this strongest white-box deblurring attack (\nv{auc.a4zs.a75}) only matches the \nv{mo.auc} AUROC that Meta-Optics~\cite{tasneem2026metaoptics} reports against EfficientNet-B0 without deblurring. In sharp contrast to our Gaussian aperture holding firm at \nv{auc.eff.a75} to \nv{auc.a4zs.a75}, privacy under the $16 \times 16$ pixel averaging baseline~\cite{ryoo2017privacy,tasneem2026metaoptics} collapses once attackers adapt to its blur, as AUROC jumps from a deceptive \nv{auc.a1zs.r16} under frozen AdaFace to \nv{auc.eff.r16}, \nv{auc.a1ft.r16} and \nv{auc.a4ft.r16} across the three fine-tuned attackers. Applying pretrained generative face restorers before frozen AdaFace also fails to recover identity on our Gaussian aperture and yields \nv{gp.gfp.a75} with GFPGAN~\cite{wang2021gfpgan} and \nv{gp.cf.a75} with CodeFormer~\cite{zhou2022codeformer}, versus \nv{gp.none.a75} without restoration (\cref{tab:attackers}). Finally, extending training to \nv{long.eff.steps} steps for EfficientNet-B0 yields \nv{long.eff.a75} AUROC, and doubling the deblurring attacker to \nv{long.a4.rsteps} U-Net and \nv{long.a4.steps} AdaFace steps yields \nv{long.a4zs.a75} frozen and \nv{long.a4ft.a75} fine-tuned (see supplementary material).

\subsection{Distance-invariant privacy across near and far faces}
To test the distance-invariance prediction of \cref{eq:ratio}, \cref{tab:distance} evaluates the EfficientNet-B0 attacker separately on near faces ($z = 0.3$~m) and far faces ($z = 1$~m) and confirms that our Gaussian aperture protects both distances equally, whereas $k \times k$ pixel averaging leaks identity at close range. At $\sigma = 75$~mm, our Gaussian aperture yields virtually identical AUROC at 0.3~m (\nv{auc.eff.a75.z03}) and 1~m (\nv{auc.eff.a75.z1}), and the circular apertures focused at infinity likewise remain flat across distance in \cref{tab:distance}, despite their higher overall AUROC. By contrast, under $16 \times 16$ pixel averaging, AUROC jumps by \nv{d.auc.r16.z}, from \nv{auc.eff.r16.z1} at 1~m to \nv{auc.eff.r16.z03} at 0.3~m, because a near face spans \nv{an.facePx.z03} sensor pixels and shrinks relative blur to $\rho = \nv{an.lr16.face03}$, and frozen AdaFace also jumps at close range (see supplementary material).

\subsection{Evaluation on real photographs}
To test whether our benchmark results transfer beyond curated datasets, we pass \nv{real.n} real photographs of one adult volunteer captured at close and far range through each simulated camera model (\cref{fig:realphoto}) and confirm that our Gaussian aperture preserves person detection while preventing gallery face matching. At $\sigma = 75$~mm, our COCO-trained Faster R-CNN locates the volunteer in all \nv{real.n} photographs with confidence at least \nv{real.a75.min}, whereas under $16 \times 16$ pixel averaging confidence falls to between \nv{real.r16.far.lo} and \nv{real.r16.far.hi} across the three far-range photographs. For face privacy, we place the two close-range face photographs at $z = 0.3$~m and $z = 1$~m and search each face across 5,750 gallery identities (LFW plus the other unblurred photograph of the volunteer). The no-blur camera matches the volunteer at rank 1 across all four queries, whereas under our Gaussian aperture ($\sigma = 75$~mm) even our strongest deblurring attacker with frozen AdaFace ranks the volunteer between \nv{real.rank.lo} and \nv{real.rank.hi}. Across the frozen and fine-tuned deblurring attackers, cosine similarity to the volunteer's unblurred gallery photograph ranges from $\nv{real.cos.lo}$ to \nv{real.cos.hi}, remaining below the highest similarity to another gallery identity at \nv{real.imp.lo} to \nv{real.imp.hi}.

\section{Discussion}
\label{sec:practical}

\paragraph{Benchmark comparison and protocol scope.}
Although Meta-Optics~\cite{tasneem2026metaoptics} evaluates its own COCO split and attacker training set, shared reference baselines confirm that our comparison remains aligned and conservative, with comparable no-blur AP (\nv{mo.clear.AP} vs.\ \nv{ap.u0}) and pixel-averaging AP (\nv{mo.lowres.AP} vs.\ \nv{ap.r8} at $8 \times 8$ and \nv{ap.r16} at $16 \times 16$), while Meta-Optics retains a slightly larger share of AP$_M$ (\nv{mo.APM} of \nv{mo.clear.APM} vs.\ \nv{apM.a75} of \nv{apM.u0} at $\sigma = 75$~mm). Following Meta-Optics~\cite{tasneem2026metaoptics}, we evaluate noise-free color images, which favors the attacker because removing color cues or adding photon noise and sensor quantization lowers AUROC further (see supplementary material).

\paragraph{Scene depth and background blur.}
Because COCO images carry no depth maps, our detection benchmark applies \cref{eq:ratio} accurately to each person from their estimated height while approximating background blur from the nearest person. In a real 3D scene, background regions farther behind the nearest person receive a smaller sensor blur $b = \sigma f/z$ in pixels than in our rendering. Because scene blur stays fixed at standard deviation $\sigma$, physically large background structures ($W \gg \sigma$) experience small relative blur $\rho = \sigma/W$. Consequently, a building facade or large sign readable from 50~m remains legible, whereas a face at 50~m still receives relative blur $\rho = \nv{an.faceRatio}$.

\paragraph{What the camera still records.}
Across the whole image, our Gaussian aperture suppresses detail below a few centimeters (facial features, small text, tattoos, and fine fabric texture) while retaining color, coarse body outlines, and position, which suffices to track a person in video or tell a red coat from a blue coat. Consequently, if the gallery photograph also passes through our Gaussian aperture ($\sigma = 75$~mm), the deblurring attackers rank the volunteer between \nv{real.camrank.lo} and \nv{real.camrank.hi} because both captures come from the same session and share hair, clothing, and lighting cues~\cite{oh2016faceless}. Our camera therefore prevents face identification against external unblurred galleries rather than same-session appearance re-identification, and multi-frame video attacks remain outside our scope.

\paragraph{Light throughput and computation.}
Our Gaussian aperture cut at $2.5\sigma$ passes \nv{an.light.pct}\% of the light of an open circular aperture of the same diameter, yet at $\sigma = 75$~mm its 375~mm clear aperture still collects far more light than a standard lens, suiting dim indoor scenes. Because the blur forms entirely in the optics before capture, the camera adds zero computational overhead and supports any standard person detector after fine-tuning on its rendered images. In practice, the radial Gaussian transmission can be realized with a printed gradient film or a binary halftone mask at the aperture stop, where halftone dots far smaller than $\sigma$ integrate into a continuous profile.

\section{Conclusion}
\label{sec:conclusion}

A camera focused at infinity produces a blur fixed in the scene with standard deviation $\sigma$ whose relative blur $\rho = \sigma/W$ does not depend on distance, and our Gaussian aperture suppresses facial frequencies without OTF sidelobes. Under the Meta-Optics protocol~\cite{tasneem2026metaoptics}, our Gaussian aperture at $\sigma = 75$~mm raises person detection AP from \nv{mo.AP} to \nv{ap.a75} and lowers face verification AUROC from \nv{mo.auc} to \nv{auc.eff.a75}, while protecting near and far faces equally and resisting white-box deblurring and generative restoration attackers. The design requires no learned optics and adds zero computational overhead, so a single Gaussian aperture serves any person detector fine-tuned on its images.

Our next step is to build a physical prototype, which \cref{eq:ratio} allows us to validate first at benchtop scale because relative blur $\rho = \sigma/W$ stays unchanged when $\sigma$ and object size $W$ are scaled down together (for example, scaling both by one tenth to $\sigma = 7.5$~mm on a standard lens, see supplementary material), before testing a full-scale prototype across distances. A second direction is to optimize the radial aperture transmission directly for the spatial-frequency gap between human bodies and faces to further improve the trade-off between person detection and face privacy.

\paragraph{Ethics.}
The real photographs show one adult volunteer who gave informed consent. No external participants were recruited, so no ethics review was carried out (see supplementary material).

\clearpage
{\small\bibliographystyle{ieeenat_fullname}\bibliography{refs}}

\end{document}